\pdfoutput=1
\documentclass[aps,pre,onecolumn,superscriptaddress,nofootinbib,longbibliography,floatfix]{revtex4-2}

\usepackage{amsmath,amssymb}
\usepackage{graphicx}
\usepackage{float}
\usepackage{placeins}

\usepackage{booktabs}
\usepackage{array}[=2016-10-06]
\usepackage{tabularx}
\usepackage[utf8]{inputenc}
\usepackage[T1]{fontenc}
\usepackage{lmodern}
\usepackage{xcolor}
\newcommand{\RQ}[1]{\textbf{RQ#1}}
\graphicspath{{figures/}}
\begin{document}

\title{Invoking the rules: how editors cite policies across Wikipedia language editions}

\author{David Abella}
\affiliation{Eurecat, Technology Centre of Catalonia, Barcelona, Spain}
\author{David Laniado}
\affiliation{Eurecat, Technology Centre of Catalonia, Barcelona, Spain}

\begin{abstract}
Wikipedia is one of the very large online platforms designated under the European Digital Services Act, and the only one not run by a company: its content is moderated by volunteers who write and enforce their own rules. How these rules are enforced matters most in politically sensitive periods such as elections, when pages must be updated as events unfold. Here we introduce a method for detecting policy and guideline citations across language editions. We apply it to three years of editing in six large editions and to pages related to the 2024 European Parliament election in 31 editions. Invoking a rule is rare, mostly the work of experienced editors, and concentrated on contested pages. The six editions share a core of rules but differ in which ones they cite most often. In English Wikipedia, rules cited together form groups that reflect both what they regulate and where editors apply them. The election brought more editing to the pages of politicians and parties, but not more invocations of rules. On these pages, content and conduct rules account for a larger share of citations, and the association between editors' rights and the kinds of rules they cite is stronger. These results show how the platform, governed by its own community, moderates content in everyday editing and around an election, and can help adapt regulations to platforms moderated by their own communities.
\end{abstract}


\maketitle

\section{Introduction}
\label{sec:intro}

Most Wikipedia pages can be edited by anyone at any moment. This openness initially raised doubts about the reliability of Wikipedia's content. Over time, the encyclopaedia gained wider acceptance, including among academics \cite{jemielniak2016bridging}. The project works thanks, among other elements, to a complex set of norms that allows each language community to organise itself. These norms grant special rights to editors with specific roles, such as ``administrators'', and set principles and limits for everyone, such as ``Neutral point of view'', a policy that requires articles to present all significant views fairly and without editorial bias \cite{wp_npov}, or ``Edit warring'', a policy that asks editors who disagree to discuss rather than repeatedly override each other's contributions \cite{wp_editwarring}.

Since the English edition was created in 2001, this set of norms has grown into an elaborate system, described as an emergent bureaucracy \cite{butler2008bureaucracy}, which varies across language communities \cite{hwang2022rules,kharazian2024governance}. Research has followed how the rules are created and revised \cite{keegan2017rules}, how they link to each other \cite{heaberlin2016norm}, and how their governance became decentralised as the project grew \cite{forte2009decentralization}. Research comparing the largest editions found that they share a core of rules \cite{hwang2022rules}. Much less is known about how editors \emph{use} and \emph{enforce} these rules \cite{viegas2007talk,kriplean2007community,beschastnikh2008policy}, in particular in recent events.

One way to study how editors use rules is to examine when they invoke them. Earlier studies identified policy citations by following links to policy pages, an approach that scales to large datasets \cite{kriplean2007community,beschastnikh2008policy}. Yet in their edit summaries, short comments explaining what they changed and why \cite{sakota2024edisum}, editors can refer to a rule by name or abbreviation without linking to it \cite{hwang2026wikipie}. A recent effort classifies revisions of English articles with large language models, to detect both when editors invoke the core content policies, explicitly or indirectly, and when an edit likely enacts them, that is, brings an article into line with the rule, whether or not the editor mentions it \cite{hwang2026wikipie}. However, to the best of our knowledge, no multilingual method is available to detect policy citations in edit summaries.

How editors enforce these rules also matters for the assessment of electoral risks. In April 2023, the European Commission designated Wikipedia as one of the first 17 very large online platforms under the Digital Services Act (DSA), those that reach at least 45 million monthly active users in the EU, and the only one of them not run by a company \cite{ec2023vlop}. The DSA requires these platforms to assess the systemic risks that stem from their services, including any actual or foreseeable negative effects on civic discourse and electoral processes, and to consider how their content moderation systems and the enforcement of their terms and conditions influence those risks \cite{dsa2022}. Wikipedia is unusual among these platforms because each language community moderates its own edition under its own rules \cite{hwang2022rules}.

The DSA risk assessment of Wikipedia rates disinformation about civic and electoral processes among its most salient risks, one that mainly challenges the community's governance and its policies on verifiability and neutrality \cite{wmf2024sram}. Some of the traffic to Wikipedia articles about political parties may come from voters considering changing their vote \cite{yasseri2016electoral}. In March 2024, the Commission issued guidelines on how these platforms should mitigate the risks to elections, with specific guidance for the European Parliament (EP) election of June 2024 \cite{ec2024elections}, the first EU-wide election after the DSA obligations took effect for Wikipedia. Dozens of language communities covered the same event at the same time. This makes it possible to compare these communities on the same event, and to contrast how they use rules on pages about politicians and parties with how they use them in everyday editing.

In this paper, we examine how Wikipedia editors invoke their community's rules in everyday editing and around the 2024 EP election. We address two sets of research questions.

We first ask how editors use the rules in everyday editing:
\begin{itemize}
\item[\RQ{1}] How often do editors cite policies to explain their edits, and which editors do so?
\item[\RQ{2}] Which rules are cited together, and which groups of rules emerge from this use?
\item[\RQ{3}] Do editors in different language editions cite the same rules on the same types of pages and on the same topics?
\item[\RQ{4}] Are rules cited more on pages where editors disagree?
\item[\RQ{5}] Do reverts that cite a rule last longer than those that do not?
\end{itemize}
We then turn to pages related to the 2024 EP election:
\begin{itemize}
\item[\RQ{6}] How did editing activity and the share of edit summaries citing a rule vary around the election?
\item[\RQ{7}] How do electoral pages differ from the rest of each edition in which rules are cited and by whom, and how do citations and vandalism vary across political groups and between biographies of women and men MEPs?
\end{itemize}

To answer these questions, we develop a method for detecting citations of policies and guidelines in edit summaries across language editions. It recognises links to policy pages as well as policy titles and shortcuts written in plain text with a project prefix, such as \texttt{WP:NPOV}, without relying on large language models. We apply the method to every revision of six large editions (English, German, Spanish, French, Italian and Polish) from 2023 to 2025, and analyse how often, where and by whom the rules are invoked. Rather than grouping the rules by an external classification, we let them group by use: we build a network of the rules that are cited together more often than expected at random, and use its communities in all the analyses by group. Finally, we examine how editors in 31 language editions invoke rules on pages related to the 2024 EP election.

\section{Materials and methods}
\label{sec:data}

\subsection{Data description}

\begin{figure}[tp]
\centering
\includegraphics[width=\linewidth]{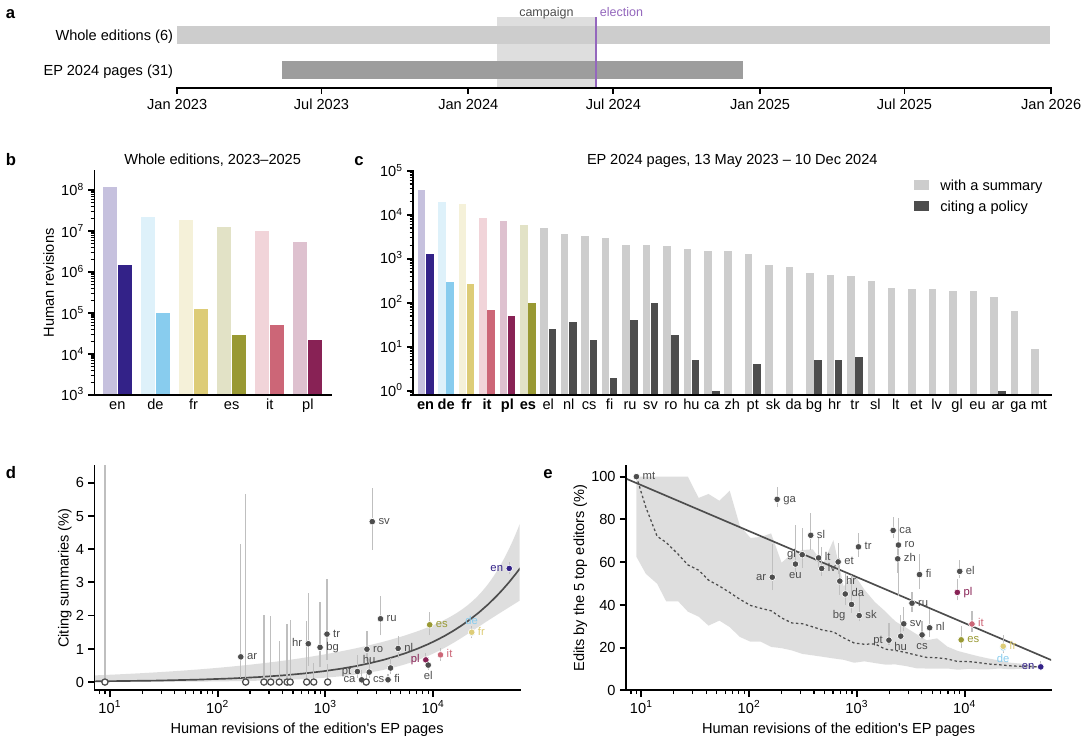}
\caption{\textbf{The two datasets.} (a) Period of the whole-edition dumps (six editions) and of the EP 2024 corpus (31 editions); shaded: campaign (6 February to 9 June 2024); line: election day. (b) Whole editions, 2023--2025: human revisions with a summary (light) and citing a policy (dark), all namespaces. (c) EP 2024 corpus, 13 May 2023 to 10 December 2024: the same for the pages of MEPs, national parties and EP groups and their talk pages. Bold: the editions that also have dumps; editions keep their colour in all figures. Log axes; editions without a citing revision have no dark bar. (d) EP 2024 corpus: share of human summaries that cite a policy in each edition (95\,\% Wilson intervals; open circles: no citing summary) against the human revisions of its EP pages, with a quasi-Poisson regression on $\log_{10}$ revisions and its 95\,\% band. (e) EP 2024 corpus: share of the registered edits made by the five most active editors of each edition (95\,\% bootstrap intervals over pages), with a least-squares line; grey band and dashed line: 95\,\% range and median when EP pages of English are taken in random order until the same number of human revisions. Editions with dumps in their colour, others in grey.}
\label{fig:data}
\end{figure}

We use two datasets: all revisions of six large editions over three years, and the pages related to the 2024 EP election in 31 editions. For the first, we use the Wikimedia history dumps \cite{wmf_mwhistory} of six editions: English (en), German (de), Spanish (es), French (fr), Italian (it) and Polish (pl), from 1 January 2023 to 31 December 2025. They list every revision with its editor type, namespace, summary and whether it was later reverted. ``Human'' means any editor except bots. There are 121 million human summaries in en, 21.8 million in de, 18.8 million in fr, 12.4 million in es, 9.9 million in it and 5.5 million in pl.

For the election, we selected in Wikidata the members of the European Parliament of the 2024--2029 term, their national parties and their EP groups \cite{wikidata_sparql}, and retrieved their pages in 31 editions, with their talk pages and full revision histories, through the MediaWiki Action API \cite{mw_api}. An earlier version of this corpus was presented in \cite{abella2025ww, abella2026zenodo}. The corpus comprises 1,085 Wikidata entities representing 796 members of the European Parliament (MEPs) and 289 national parties and EP groups. English has a page for almost all of them, while the other editions cover mostly their own country and the parties (Supplementary Fig.~\ref{fig:coverage}). Between 13 May 2023 and 10 December 2024 these pages have 127,346 human revisions with a summary, of which 2,310 cite a policy. The same pages are also identified in the six dumps.

\begin{figure}[tp]
\centering
\includegraphics[width=\linewidth]{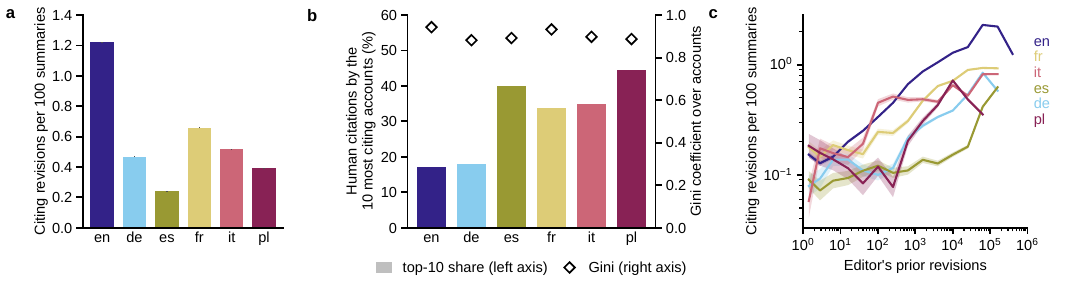}
\caption{\textbf{How often policies are cited, and by whom.} Human revisions with a summary, six editions, 2023--2025. (a) Citing revisions per 100 summaries, with 95\,\% Wilson intervals \cite{wilson1927} (narrower than the line). (b) Bars (left axis): share of the edition's citations made by its ten most citing accounts. Diamonds (right axis): Gini coefficient of citations over citing accounts. (c) Citing rate of registered editors by the number of revisions they had made before, in logarithmic bins, with 95\,\% Wilson bands. Bins with fewer than 50 editors are not shown. Each edition keeps its colour in all figures.}
\label{fig:rq1}
\end{figure}

The citing rate tends to be higher in editions whose electoral pages receive more human revisions (Fig.~\ref{fig:data}d). Swedish and Russian lie above the trend because their revert tool writes a link to its own page (``Rollback'') in the summary. In smaller editions the pages are also written by fewer people: the share of registered edits made by the five most active editors falls by 22 percentage points for each tenfold increase in activity (Fig.~\ref{fig:data}e). Part of this concentration is mechanical, since a few hundred revisions cannot be spread over many editors. We therefore sample electoral pages from English Wikipedia in random order until we reach the number of human revisions observed in each edition. Thirteen editions with fewer than 3,000 human revisions stay within the range expected in that case, whereas Irish, Slovenian, Turkish, Catalan, Chinese and Romanian lie significantly above it.

\subsection{Policy citations}

We identify policy citations in edit summaries in four steps. First, we build the list of policies: the pages that are direct members of the English categories of policies and guidelines and, through their interlanguage links, the equivalent page of each edition. Second, we collect the names under which each page can be cited: its title and the registered shortcuts listed in the shortcut templates of the English and the local page, such as \texttt{WP:NPOV} for ``Neutral point of view''. English shortcuts are accepted in every edition, since editors of other editions also cite rules by English shortcuts that do not exist in their own edition. Third, we take the project prefixes of each edition, that is, the name of the project namespace and its aliases as declared by the wiki (\texttt{Wikipedia:}, \texttt{WP:} and their local equivalents), completed with prefixes that editors use but the wiki does not declare. Finally, we extract the targets of links in each human edit summary and analyse the resulting text, matching each project prefix and the title or shortcut that follows it against our list. We ignore case and treat hyphens and underscores alike. Each match is mapped to its English page, so the same policy counts as one across editions, and a policy counts once per revision, however many times and under whichever names it appears.

In both datasets, these matches include links to policy pages and plain-text references. The prefix helps distinguish shortcuts from ordinary words across languages. For example, \texttt{WP:OR} refers to the English policy ``No original research'', whereas \emph{or} in French can mean ``gold''. An editor may also apply a rule without mentioning it.

\section{Results}
\label{sec:results}

\begin{figure}[tp]
\centering
\includegraphics[width=0.9\linewidth]{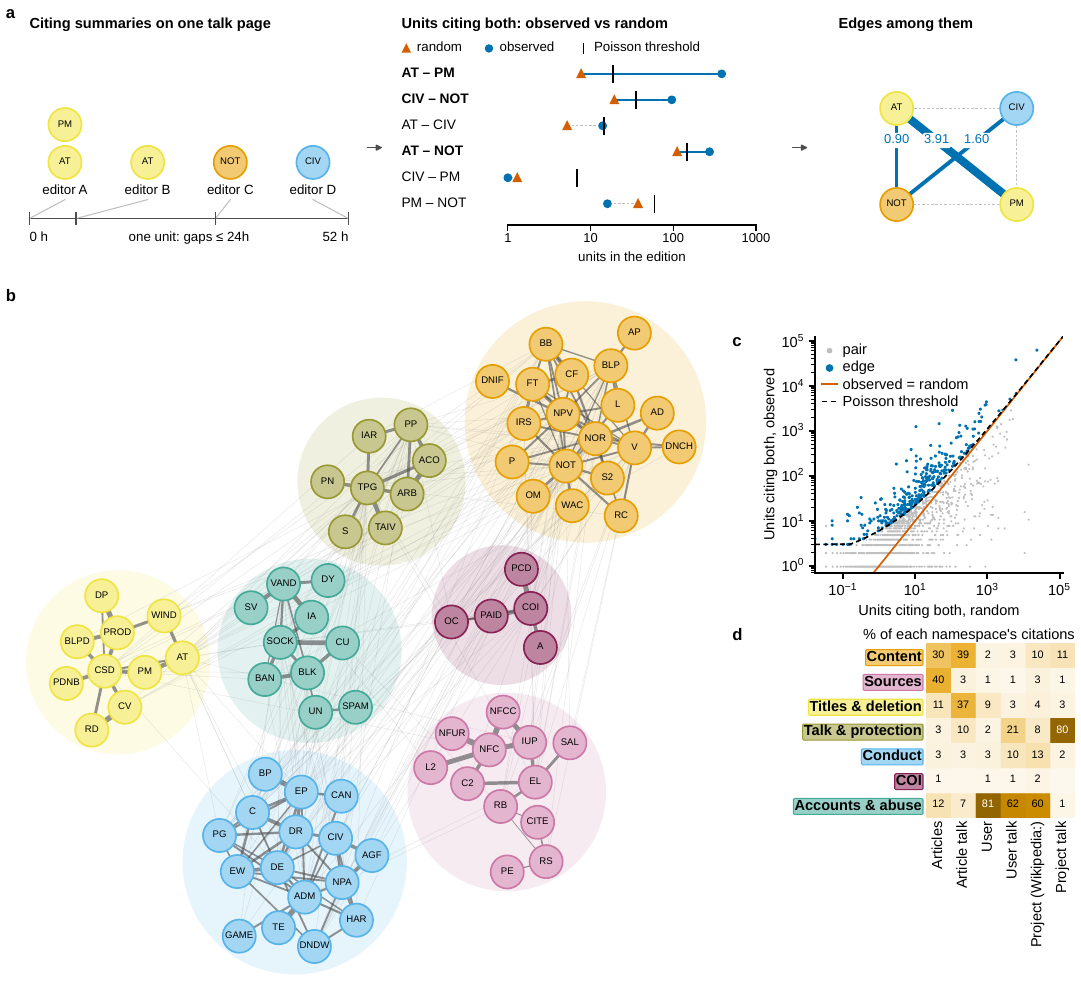}
\caption{\textbf{The network of policies cited together in English Wikipedia.} Human citing summaries, 2023--2025. (a) Construction on a real example. Left: citing summaries of four editors on one talk page; summaries less than 24 hours apart form one unit. Centre: for each pair of policies in the unit, the units of the edition where both are cited (blue circle) and the number expected at random (orange triangle; log axis). The black tick is the smallest count that passes the Poisson test. Bold pairs with a solid line pass it (and have at least three editors); dotted pairs do not. Right: the resulting edges, with weight $\ln(\text{observed}/\text{random})$. (b) The network: 80 policies, 335 edges. Shaded discs are the seven Louvain communities, coloured and named as in d; edge width shows the weight. Abbreviations in Supplementary Table~\ref{tab:abbrev}. (c) All pairs: observed against random counts. Blue: edges; grey: other pairs; orange line: observed = random; dashed curve: Poisson threshold. (d) Share of each namespace's citations (column) going to each community (row), in per cent.}
\label{fig:network}
\end{figure}

\subsection{Few editors cite rules, and they are experienced}
\label{sec:rq1}

We first ask how common citing is and who does it, and how the rate changes with the editor's experience. Citing a policy is rare in every edition (Fig.~\ref{fig:rq1}a). In English, 1.22 of every 100 summaries cite a policy, in Spanish 0.24, and the other editions lie between the two. Citations are highly concentrated among the accounts that make them (Gini coefficient 0.88--0.94; Fig.~\ref{fig:rq1}b), and the ten most citing accounts alone make 17--18\,\% of the citations in English and German, and 34--45\,\% in the four smaller editions. A similar pattern holds for editing on electoral pages, where the five most active editors account for a larger share of edits in smaller editions (Fig.~\ref{fig:data}e).

Who these editors are becomes clearer when we follow the rate along the editor's career (Fig.~\ref{fig:rq1}c). In every edition, the rate grows with the number of revisions an editor has made before. Editors with about 10,000 previous revisions cite 3.3 (pl) to 8.3 (en) times more often than editors with fewer than 100. Citing a rule is therefore a practice of a small group of experienced editors, and the patterns described in the rest of the paper are mostly the patterns of this group.

\subsection{Rules are cited together by subject and by place}
\label{sec:network}

Rules are rarely applied one at a time. A dispute on a page may involve several of them, and the rules that editors invoke together show which ones they treat as related in practice. To find these relations, we build a network in which two policies are connected when editors cite them together more often than expected by chance, and we then look for groups of rules in this network.

Two policies rarely appear in the same summary, but they are often cited on the same page within a short time. We therefore group citing summaries on each page into \emph{units}. Two consecutive citing summaries belong to the same unit if they are less than 24 hours apart (Fig.~\ref{fig:network}a, left). For each pair of policies, we count the number of units $k$ in which both are cited. A high count alone does not mean that two rules are related, because popular policies meet often by chance. We compare $k$ with its expected value $\mu$ in random data that keep how many policies each unit cites and how often each policy is cited \cite{strona2014curveball}. A pair becomes an edge only if $k$ is significantly above $\mu$ \cite{benjamini1995fdr} and the pair appears in at least three units, by at least three editors (Fig.~\ref{fig:network}a, centre). In the example of Fig.~\ref{fig:network}a, 3/6 pairs become edges (right): AT and CIV appear together 2.7 times more than expected, but in only 14 units, one short of the threshold: with such small counts, chance alone could produce the excess (Supplementary Fig.~\ref{fig:s1}).

Of the 5,995 pairs of rules in English Wikipedia, 337 pass the statistical test and 335 also meet the requirement of at least three editors (Fig.~\ref{fig:network}c and Supplementary Fig.~\ref{fig:s1}e). To verify that the network is not a product of chance, we apply the same procedure to 100 random versions of the data: it gives no edges at all. It is also stable in its construction: another statistical test gives almost the same network, with the same large communities (Supplementary Fig.~\ref{fig:s2}), and the number of edges changes little as we vary the maximum gap between consecutive citing summaries from one hour to several days (Supplementary Fig.~\ref{fig:s5}). A large network emerges only in English. The other editions give much smaller networks, with 35 edges in German, 23 in French, 21 in Spanish, 19 in Italian and 2 in Polish, and the groups of rules found in German and French match the English ones only slightly better than chance (Supplementary Fig.~\ref{fig:s4}). We therefore describe the groups of rules with the English network.

\begin{figure}[tp]
\centering
\includegraphics[width=\linewidth]{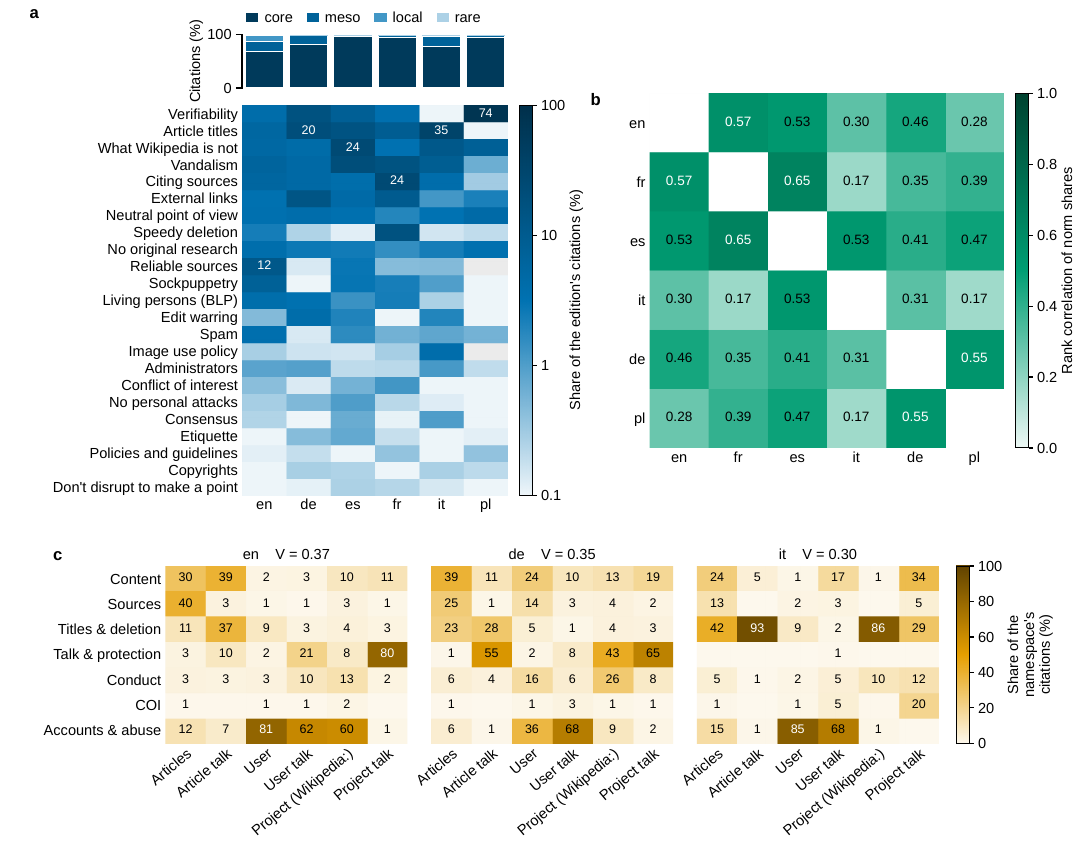}
\caption{\textbf{A shared core of policies, used differently by edition and namespace.} Human citations, 2023--2025. A policy is present in an edition if it receives at least 0.1\,\% of its citations. (a) Top: share of citations to core policies (present in at least four editions), meso (two or three), local (one) and rare (none). Bottom: share of the edition's citations received by each core policy (log colour scale); the largest value of each column is printed. (b) Spearman correlation between the citation shares of two editions, over policies present in at least three editions. (c) Community $\times$ namespace for English, German and Italian: share of each namespace's citations (column) going to each community of the English network (row; Supplementary Table~\ref{tab:communities}), in per cent, with Cramér's $V$ \cite{cramer1946} above each panel.}
\label{fig:core}
\end{figure}

The English network is modular: its policies form groups that are densely connected inside and sparsely connected to each other (modularity 0.40; Fig.~\ref{fig:network}b). To identify these groups we use the Louvain method \cite{blondel2008louvain}, which partitions a network by maximising its modularity and does not require the number of groups to be fixed in advance. The policy citation network of English Wikipedia shows seven communities (Fig.~\ref{fig:network}b), whose policies are listed in Supplementary Table~\ref{tab:communities}. Five gather rules on one subject: content (19 policies, such as ``Verifiability'' and ``Neutral point of view''), sources and copyright (12), titles and deletion (10), conduct (16, such as ``Disruptive editing'' and ``Edit warring'') and conflict of interest (5). The other two are defined by where they are used (Fig.~\ref{fig:network}d). One, with vandalism, spam and blocking, takes 81\,\% of the citations on user pages; the other, with talk page guidelines, protection and arbitration, takes 80\,\% of those on project talk pages. In their citations, editors thus group rules both by what they regulate and by where they apply them.

\begin{figure}[tp]
\centering
\includegraphics[width=\linewidth]{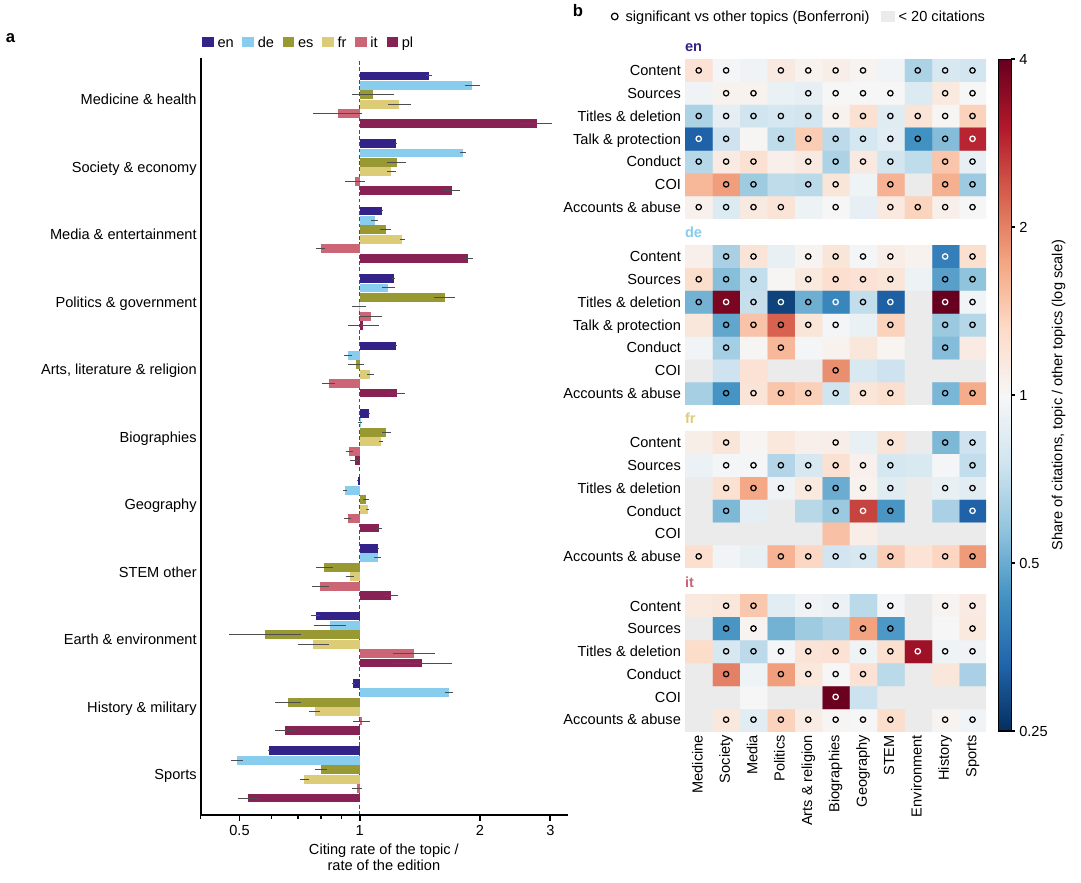}
\caption{\textbf{Topics: where citations are frequent and which communities of rules they involve.} Human revisions on pages with a topic (Wikimedia article-topic model, December 2020; talk pages take the topic of their article), 2023--2025. (a) Citing rate of each topic divided by the rate of the edition, with 95\,\% intervals (log axis). Above 1, the topic cites more than average. (b) Share of each community in a topic divided by its share in the other topics (log colour scale, 0.25 to 4), for English, German, French and Italian. Open circles: the difference is significant (Dirichlet log-odds \cite{monroe2008fightin}, Bonferroni over the 77 cells of an edition). Grey: fewer than 20 citations. Spanish and Polish have too few citations per cell.}
\label{fig:topics}
\end{figure}

These communities differ from the way the English Wikipedia community classifies its own rules, where each page is marked as a policy or a guideline, and editors categorise them by subject: policies into six kinds (conduct, content, deletion, enforcement, legal and procedural) \cite{wp_listpolicies}, and guidelines into seven, from behaviour and content to naming and style \cite{wp_listguidelines}. This classification describes what each rule is about, but not in which contexts the rules are cited, nor which patterns their citations follow (five of the communities gather rules on one subject, as the classification does; the other two rather gather rules by the place where they are applied). We use this emergent classification to describe the kinds of rule cited in the rest of the paper.

\subsection{A shared core of rules, used in different ways}
\label{sec:core}

The largest editions share a core of rules when they write them \cite{hwang2022rules}. We now ask whether they also share it when they cite them, or whether each edition relies on a different part of it. We call a policy \emph{core} if it receives at least 0.1\,\% of the citations in four or more editions.

Most citations go to this core in every edition, from 69\,\% in English to 97\,\% in Spanish (Fig.~\ref{fig:core}a, top). Within the core, however, the most frequently cited rule varies across editions (Fig.~\ref{fig:core}a, bottom): ``Reliable sources'' in English, ``Article titles'' in German and Italian, ``What Wikipedia is not'' in Spanish, ``Citing sources'' in French and ``Verifiability'' in Polish, which alone takes 74\,\% of its citations. Pairs of editions rank the policies only weakly to moderately alike (Spearman correlation 0.17--0.65; Fig.~\ref{fig:core}b). The editions thus share a set of rules, as earlier work found for rule making \cite{hwang2022rules}, but each relies on a different part of it.

The mix of rule communities also varies by type of page (Fig.~\ref{fig:core}c). As in the English network (Fig.~\ref{fig:network}d), Talk \& protection rules dominate on project talk pages in German (65\,\% of the citations), and Accounts \& abuse rules on user pages in Italian (85\,\%). In German, however, Accounts \& abuse takes only 36\,\% of the citations on user pages, and Italian concentrates on titles and deletion, which take 93\,\% of the citations on article talk pages and 86\,\% in the project namespace. Each edition thus applies its rules in different places.

Namespaces describe the kind of page, but not its subject. Topics offer a comparison that holds the subject fixed, because the same subjects are covered in every edition. We assign topics with the Wikimedia article-topic model \cite{johnson2021topics}, and compare the citing rate of each topic with that of its edition, and the communities cited in each topic with those cited in the other topics.

\begin{figure}[tp]
\centering
\includegraphics[width=\linewidth]{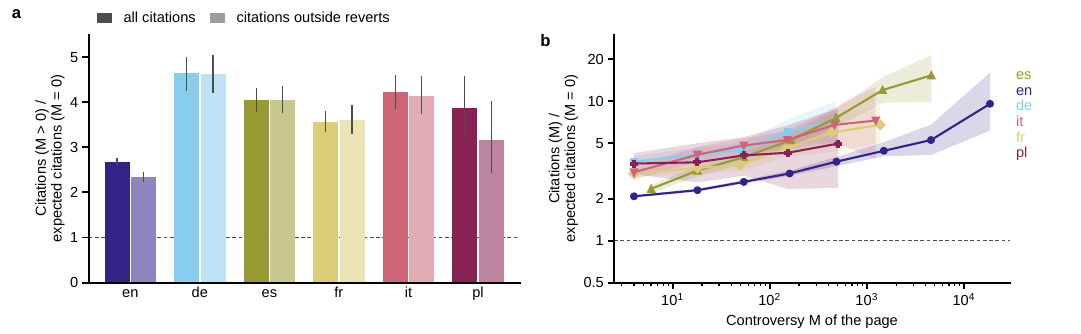}
\caption{\textbf{Editors cite rules more often on contested pages than on equally active pages with $M=0$.} Articles with their talk pages, at least ten human summaries, 2023--2025. (a) Citations on contested pages ($M>0$) divided by the citations expected at the rate of $M=0$ pages of the same activity ($\log_2$ bins of summaries), Eq.~\eqref{eq:oe}. Dark: all citations. Light: without citations made in reverts. (b) The same ratio by level of controversy $M$ (half-decade bins, at the median $M$ of each bin; bins with fewer than 20 pages omitted). Intervals and bands are 95\,\% Poisson bootstrap over pages \cite{hanley2006poisson}. Dashed line: no difference.}
\label{fig:conflict}
\end{figure}

Some topics behave alike across editions (Fig.~\ref{fig:topics}a). Sports pages cite less than average in all six editions, and medicine pages more in five of them. Others change direction: history pages cite 1.7 times the average in German, and less than average in Spanish, French and Polish. Which rules are cited in each topic differs even more between editions (Fig.~\ref{fig:topics}b). Politics pages, for example, over-cite Accounts \& abuse (1.19) and Content (1.14) rules in English, whereas in German they over-cite Talk \& protection (2.3), Conduct (1.6) and Accounts \& abuse (1.5) rules and cite Titles \& deletion rules about a quarter as often as other topics (0.28). To assess how much sampling variation might account for these differences, we compare citation profiles across and within editions. Profiles from different editions agree less (Kendall $\tau$ 0.03--0.30) than those of two random halves of the same edition (0.40--0.88). The same subject therefore draws on different rules in different editions.

\subsection{Rules are cited where editors disagree}
\label{sec:conflict}

Rules give editors a shared reference to settle disagreements. If they serve this purpose, they should be cited more on pages where editors disagree. We measure disagreement with the controversy index of Yasseri et al.\ \cite{yasseri2012dynamics}, which weights each pair of editors who revert each other by the number of edits made by the less active of the two. We exclude the pair with the largest weight and multiply the remaining sum by the number of editors involved in mutual reverts.
\begin{equation}
M = E \sum_{(i,j)\in P\setminus\{p^*\}} \min(N_i, N_j),
\end{equation}
where $P$ is the set of pairs of editors who reverted each other on the page, $p^*$ is one pair with the largest weight, $N_i$ is the number of edits by editor $i$ on the page and $E$ is the number of distinct editors in $P$. A page is contested if $M>0$, which requires at least two such pairs.

Contested pages are also more active, and more active pages cite more, so a direct comparison would mix conflict with activity. We therefore compare contested pages with uncontested pages ($M=0$) of the same activity, through the ratio of observed to expected citations:
\begin{equation}
\mathrm{O/E} = \frac{\sum_s k_s^{(1)}}{\sum_s n_s^{(1)}\, k_s^{(0)}/n_s^{(0)}},
\label{eq:oe}
\end{equation}
where $s$ are bins of activity, $k$ citing revisions, $n$ summaries, $(1)$ contested and $(0)$ uncontested pages. The denominator is the number of citations that contested pages would receive if they cited like uncontested pages of the same activity, so a ratio of 1 means no difference. We use this ratio again to compare reverts and electoral pages.

Contested pages receive 2.7 (en) to 4.6 (de) times the expected citations (Fig.~\ref{fig:conflict}a). The excess persists when we exclude citations made in reverts. It also grows with the level of conflict (Fig.~\ref{fig:conflict}b), in English from 2.1 on mildly contested pages to 9.6 on the 86 most contested ones. Rules are thus invoked where editors disagree, beyond what the activity of these pages would predict.

\subsection{Cited reverts last longer, mostly because of who cites}
\label{sec:reverts}

A revert is the most direct way of enforcing a rule, and also one that other editors can undo. Naming a rule in a revert may make it harder to contest. We call a revert \emph{undone} when it is reverted later, and compare reverts with and without a citation made before 1 July 2025, which leaves six months of follow-up.

\begin{figure}[tp]
\centering
\includegraphics[width=\linewidth]{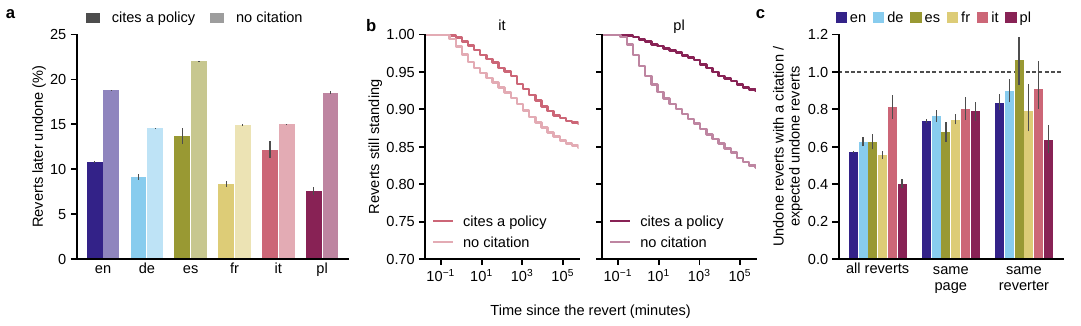}
\caption{\textbf{Reverts that cite a policy are undone less often, but less so when each reverter is compared with themselves.} Human reverts from 1 January 2023 to 30 June 2025, followed to 31 December 2025. (a) Share of reverts later undone, with and without a citation (95\,\% Wilson intervals). (b) Share of reverts still standing over time (minutes, log axis) in two contrasting editions, Italian and Polish (life tables). (c) Undone cited reverts divided by the number expected at the rate of uncited reverts: overall, on the same page, and by the same reverting editor. Intervals: 95\,\% Katz interval overall; Poisson bootstrap over pages or editors otherwise. Dashed line: no difference.}
\label{fig:reverts}
\end{figure}

Cited reverts are undone less often in all editions (Fig.~\ref{fig:reverts}a): 7.6--13.7\,\%, against 14.6--22.0\,\% without a citation. The gap appears within minutes and lasts for months (Fig.~\ref{fig:reverts}b); it is small in Italian and large in Polish.

This gap need not come from the citation itself. The editors who cite are experienced (Fig.~\ref{fig:rq1}c), and they may simply make reverts that are less often contested. To separate the two, we apply the ratio of Eq.~\eqref{eq:oe} to undone reverts, comparing cited with uncited reverts overall, on the same page, and by the same editor (Fig.~\ref{fig:reverts}c). Overall, cited reverts are undone 0.40--0.81 times as often as expected. When each editor is compared with themselves, the ratio rises to 0.64--1.07, and it is no longer clearly below 1 in Spanish and Italian. In English, the ratio rises from 0.57 to 0.84, closer to parity. A smaller gap remains within editors in four editions. It is consistent with a citation making a revert harder to contest, but also with editors citing when they are more confident; our data do not allow us to distinguish the two.

\subsection{The election brought more editing, not more citing}
\label{sec:ep}

During an election, the pages of politicians and parties must be updated as events unfold, and their content may become more contested. We ask whether editors cited rules more frequently as editing activity rose around the 2024 EP election. We follow the electoral pages week by week in all 31 editions, and compare them with the rest of their edition in the six editions with dumps.

\begin{figure}[tp]
\centering
\includegraphics[width=\linewidth]{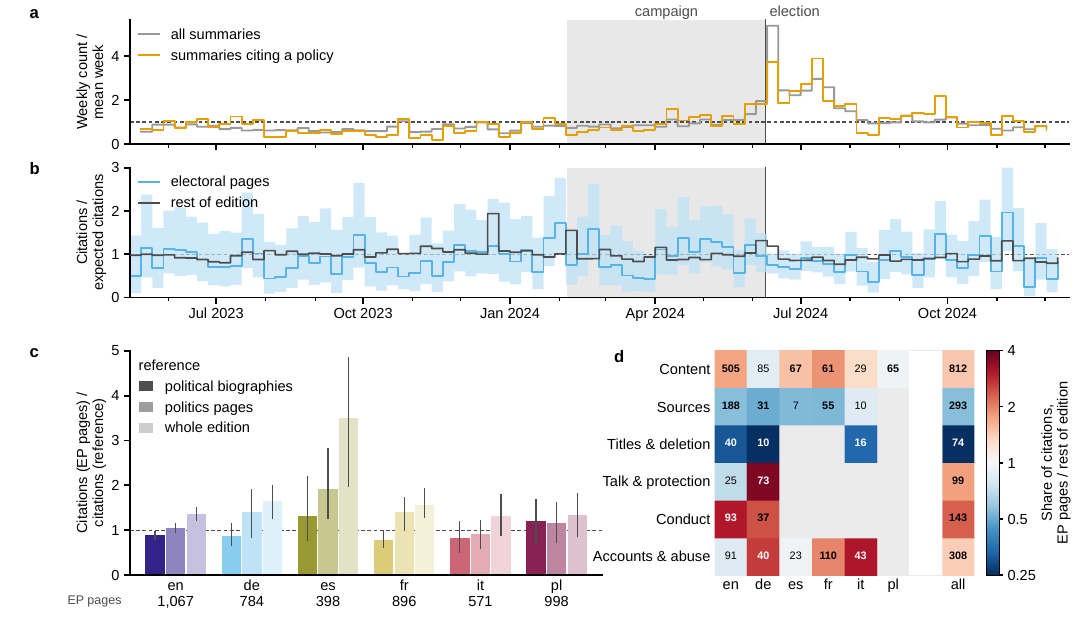}
\caption{\textbf{Editing activity, citation rates and the rules cited around the 2024 EP election.} (a) MEP, party and EP group pages in 31 editions, 13 May 2023 to 10 December 2024: weekly summaries (grey) and citing summaries (orange), each divided by its average week. Shaded: campaign (6 February to 9 June 2024); vertical line: election day. (b) Six editions (dumps): weekly citations divided by those expected at each set's own rate over 2023--2025, for electoral pages (blue, 95\,\% Poisson band) and the rest of the edition (black). (c) Citations on electoral pages divided by those expected at the rate of political biographies, politics pages and the whole edition, at the same activity (95\,\% bootstrap intervals over pages; number of electoral pages under each edition). (d) Share of each community of rules on electoral pages divided by its share in the rest of the edition (log colour scale), per edition and pooled over the six editions (``all''; indirect standardisation: the expected citations of each edition follow its own shares). COI, with fewer than five citations in every cell, is not shown. Numbers: citations on electoral pages; bold: significant after Bonferroni correction; grey: fewer than five citations.}
\label{fig:ep}
\end{figure}

The number of edits (with summaries) peaked in the week after the election, reaching more than five times the weekly average. The number of edits citing a rule also rose (Fig.~\ref{fig:ep}a). During the campaign, we observed 1.07 times the expected number of citing revisions across the 31 editions and 0.98 times the expected number on electoral pages in the six editions with complete histories (Fig.~\ref{fig:ep}b).

Over the whole period, electoral pages cite more than the average page of their edition, 1.3--3.5 times (Fig.~\ref{fig:ep}c). They are, however, a particular kind of page. Using political biographies with similar editing activity as the reference, we obtain ratios of 0.79--1.31 (Eq.~\eqref{eq:oe}). The 95\,\% intervals lie below one in English and French and include one in the other four editions. The excess relative to the edition as a whole therefore depends on the choice of reference pages.

\subsection{Electoral pages cite other rules, and their editors specialise more}
\label{sec:epgroups}

Even if the overall citing rate varies little during the campaign, editors may invoke different rules on electoral pages than elsewhere. We compare the share of each community among the citations of electoral pages with its share in the rest of the edition (Fig.~\ref{fig:ep}d). To pool the six editions, we use indirect standardisation: the expected citations of each edition follow its own shares, so that differences between editions do not appear as differences between electoral and other pages.

\begin{figure}[tp]
\centering
\includegraphics[width=0.98\linewidth]{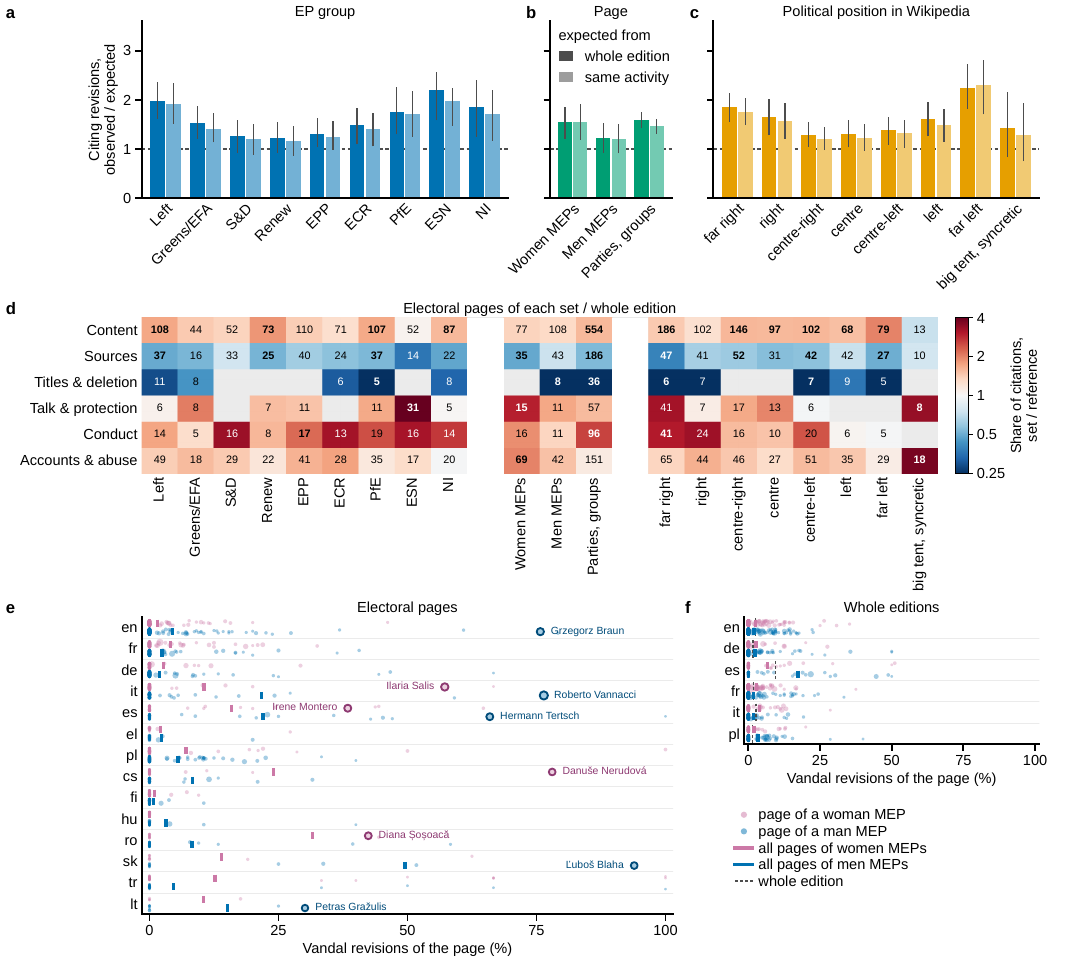}
\caption{\textbf{Citations and vandalism on EP 2024 pages by political group, gender and political position.} Electoral pages of six editions (dumps), human revisions with a summary, 2023--2025. (a) Citing revisions divided by those expected at the rate of the whole edition (articles and talk pages, 2023--2025; dark) and of pages of the edition with the same activity ($\log_2$ bins of human summaries; light), by EP group from left to right; sets with fewer than 20 pages are not shown. (b) The same by kind of page. (c) The same by political position of the party in Wikipedia (infobox ``Political position'', read from Wikidata in December 2026; MEPs take that of their current party), from far right to far left, then big-tent and syncretic parties, kept apart. A party with labels in several positions counts in each, and once in a position that holds two of its labels. Wikipedia's labels are grouped: far right = far-right, radical right and right-wing extremism; right = right-wing and national conservatism; far left = far-left and radical left; left = left-wing; centre = centrism. 95\,\% Poisson bootstrap intervals over pages \cite{hanley2006poisson}; dashed line: no difference. (d) Share of each community of rules among the citations of the electoral pages of each EP group, kind of page and political position divided by its share in the whole edition (log colour scale), pooled over the six editions by indirect standardisation as in Fig.~\ref{fig:ep}d. COI, without five citations in any cell, is not shown. Numbers: citations; bold: significant after Bonferroni correction within each block ($z$ of the log ratio from a bootstrap over pages); grey: fewer than five citations. (e) Vandalism on pages of women and men MEPs in the EP 2024 corpus (13 May 2023 to 10 December 2024), editions with at least 20 vandal revisions on MEP pages: share of vandal revisions of each page of a woman (pink, upper) or man (blue, lower) MEP (point size: revisions) and of all their pages together (bar). Ringed and named: the page whose removal moves the bar by at least 5 percentage points (groups with at least 20 vandal revisions), and any page with at least 100 vandal revisions that are more than half of its revisions. (f) The same for the pages of MEPs in the dumps (six editions, 2023--2025); dashed: all article and talk pages of the edition. Vandal revisions follow the same four rules in both datasets: revert summary naming vandalism, revert by a bot, logged-out edit reverted within 60 seconds, hidden edit reverted within 600 seconds.}
\label{fig:epgroups}
\end{figure}

Across the six editions, Conduct rules account for more than twice the share of citations on electoral pages that they do elsewhere. Content rules, such as ``Biographies of living persons'' and ``Neutral point of view'', also account for a larger share, as do Talk \& protection and Accounts \& abuse. Rules on sources, titles and deletion account for a smaller share. The largest difference concerns Conduct in English, Talk \& protection in German and Accounts \& abuse in French and Italian (Fig.~\ref{fig:ep}d).

These communities were found in a network that includes the electoral pages, which might have shaped them. The electoral pages contribute little to it: 98 of its 167,714 units. After we exclude electoral pages, edge overlap and agreement between partitions both fall within the ranges observed in 20 random comparisons, each excluding a set of pages with a similar number of units. The rebuilt network gains 17 edges, compared with a median of 9 in the random comparisons (Supplementary Table~\ref{tab:ep_network}). The ratios of Conduct, Content, Sources and Accounts \& abuse do not change. Six policies, among them ``Article titles'', move into Talk \& protection, however, and the excess of this community on electoral pages disappears. The excess of Talk \& protection rules therefore depends on where a few policies fall, whereas the other differences do not.

Electoral pages also combine rules of different communities more often. In English, pairs of policies cited in the same unit on electoral pages belong to the same community 1.4 times as often as expected if the policies were assigned to communities at random, against 2.2 times in the rest of the edition. Citations on these pages thus mix rules of different kinds more than elsewhere. The other editions have too few units on electoral pages for this comparison.

Electoral pages are not a homogeneous set. We therefore ask which of them attract citations: by EP group, by kind of page (biographies of women and men MEPs, and pages of parties and groups), and by political position. The political position is the one Wikipedia gives in the infobox of the party, grouped into seven positions from far right to far left (caption of Fig.~\ref{fig:epgroups}); an MEP takes the position of their current party, and about 80\,\% of party pages and biographies have one. We compare each set with its whole edition with Eq.~\eqref{eq:oe}, overall and at the same activity.

\begin{figure}[tp]
\centering
\includegraphics[width=\linewidth]{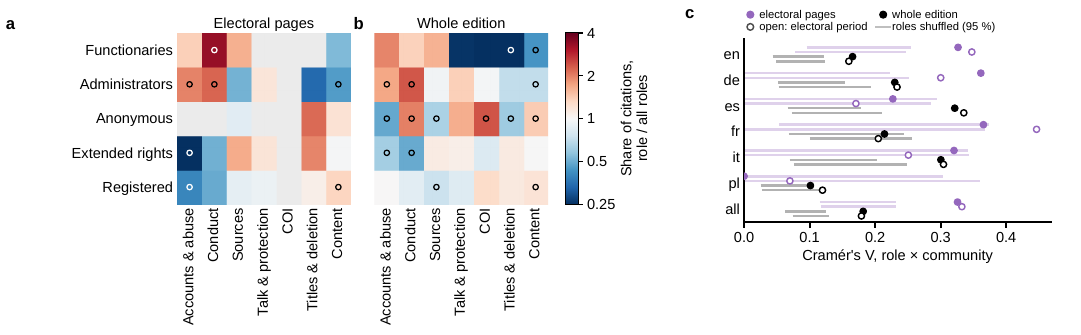}
\caption{\textbf{Editors with different rights cite different kinds of rule.} (a) Electoral pages of six editions (dumps, article and talk pages, 2023--2025, human editors): share of each community of rules among the citations of a role divided by its share among all roles, pooled over editions by indirect standardisation (log colour scale). Circles: significant after Bonferroni correction ($z$ of the log ratio from a bootstrap over editors); grey: fewer than five citations. (b) The same for the whole editions. Rows and columns follow the first axis of a correspondence analysis of the whole-edition table (Pearson residuals), which places each role next to the communities it over-cites; (a) keeps the same order. (c) Strength of the association between role and community (Cram\'er's $V$ of the role $\times$ community table: 0 when all roles cite the communities in the same proportions, 1 when the role fixes the community; bias-corrected by subtracting the degrees of freedom from $\chi^2$) per edition and pooled, for electoral pages (purple) and the whole edition (black), over 2023--2025 (filled) and in the electoral period (open); bars: 95\,\% range when roles are shuffled among the editors of each edition (200 shuffles).}
\label{fig:roles}
\end{figure}

Every set of electoral pages cites more than its edition (Fig.~\ref{fig:epgroups}a--c), as electoral pages do as a whole (Fig.~\ref{fig:ep}c). The excess is smallest for the four mainstream groups (Renew, S\&D, EPP and Greens/EFA; 1.2--1.5) and largest for ESN, the Left, the non-attached members and PfE (1.8--2.2). By political position it is highest at the two ends, far left (2.24) and far right (1.84), and lowest for centre-right, centre and centre-left parties (1.3--1.4). Comparing with pages of the edition with the same activity changes these values little (light bars).

Among electoral pages, however, activity accounts for most of the difference between groups, because on electoral pages the citing rate rises more steeply with activity than in the edition as a whole. Far-right pages (PfE and ESN) have on average twice as many summaries as mainstream ones. Among electoral pages of the same edition, they cite 1.44 times as much as mainstream ones, but only 1.15 times, a difference that is no longer significant, when compared with electoral pages of the same activity. Activity may itself reflect contention, so this does not mean that politics plays no role. It means that a single edit on a far-right page is not clearly more likely to invoke a rule.

The communities cited repeat the pattern of Fig.~\ref{fig:ep}d in most sets (Fig.~\ref{fig:epgroups}d). Where the difference is significant, Content rules are cited more than in the edition, and Sources and Titles \& deletion rules less. The sets differ little from each other. The strongest contrasts are Talk \& protection rules on ESN pages (5.4 times their share in the edition) and Conduct rules on far-right pages (3.0). Biographies of women also cite more Talk \& protection and Accounts \& abuse rules. In the electoral period, no community changes significantly with respect to the same pages in the rest of 2023--2025. Only English has enough citations for most communities in this comparison.

Biographies of women cite more than their edition (1.55), and those of men less clearly so (1.22; Fig.~\ref{fig:epgroups}b). Compared directly, the difference between them is not significant (1.27, and 1.19 at the same activity).

Vandalism offers a second view of how pages of women and men are treated. We label a revision as vandal with the same four rules in both datasets (caption of Fig.~\ref{fig:epgroups}), and compare the share of vandal revisions on each page with that on all pages of MEPs of the same gender in the edition (Fig.~\ref{fig:epgroups}e, f). Across the 31 editions, we find no clear difference between biographies of women and men MEPs in the share of revisions flagged as vandalism. The ratio for women relative to men, standardised by edition, is 0.81. Where one gender's pages show much more vandalism, a single page usually accounts for it. The pages of Danu\v{s}e Nerudov\'a, Diana \c{S}o\c{s}oac\u{a} and Ilaria Salis account for much of the vandalism on pages of Czech, Romanian and Italian women, and that of Roberto Vannacci on pages of Italian men. On English Wikipedia, 76\,\% of revisions to the article on Grzegorz Braun are flagged as vandalism. This single article accounts for just over half of all such revisions to biographies of male MEPs in that edition.

In the dumps, no single page moves its group by more than 2.2 points. Pages of MEPs are vandalised at rates close to their edition's, except pages of Spanish men (17\,\% against 9.5\,\%), an excess that remains without the page of Alvise P\'erez, which holds 41\,\% of their vandal revisions. Differences between genders within an edition are therefore better described as a few heavily targeted pages than as a general pattern.

Citing is concentrated among experienced editors (Fig.~\ref{fig:rq1}c), but editors also hold different rights, and with them different tasks, which electoral pages may call on differently. We take the role of each editor from the user groups in the dumps: anonymous, registered, extended rights (rollbackers, patrollers, reviewers), administrators, and functionaries (checkusers, oversighters and above). Editions name their groups differently, and German has no extended-rights group. For each role we divide the share of each community among its citations by its share among all roles, pooled over editions as above (Fig.~\ref{fig:roles}).

In the whole edition (Fig.~\ref{fig:roles}b), roles differ in the rules they cite. Administrators cite Conduct rules 2.4 times their share among all roles, more Accounts \& abuse rules and fewer Content rules. Editors with extended rights, who revert vandalism with tools, cite fewer Conduct and Accounts \& abuse rules. Anonymous editors cite more Conduct, COI and Content rules, and fewer Accounts \& abuse, Sources and Titles \& deletion rules. The same division appears on electoral pages (Fig.~\ref{fig:roles}a): administrators cite more Accounts \& abuse and Conduct rules and few Content rules, functionaries cite Conduct rules 3.4 times their share, and editors with extended rights cite few Accounts \& abuse rules. Registered editors, in contrast, cite more Content rules and fewer Accounts \& abuse rules.

Citations cluster in editors, so part of any association between roles and communities comes from individual habits. We measure the association with Cram\'er's $V$ and compare it with its value when roles are shuffled among the editors of each edition, each editor keeping their citations (Fig.~\ref{fig:roles}c). Roles specialise beyond that in the whole edition (bias-corrected Cram\'er's $V$ 0.18, against 0.09 with shuffled roles), and more on electoral pages (0.33 against 0.17). Estimates for the electoral period alone are close to those for the full three years (0.33 on electoral pages and 0.18 across the edition).

\section{Conclusions}
\label{sec:conclusions}

The network of rules cited together on English Wikipedia reveals seven communities. Five group rules by subject, covering content, sources, titles and deletion, conduct and conflict of interest. The other two reflect where editors invoke the rules. One accounts for most citations on user pages and the other for most citations on project talk pages.

Editors rarely cite a rule when explaining an edit, and those who do are mostly experienced. Yet on contested pages they cite rules far more often than editing activity alone would predict. Reverts that cite a rule are less often undone, although the difference narrows when we compare reverts by the same editor.

Editing activity on pages about elected members and parties peaked just after the 2024 EP election. On electoral pages, rules on content and conduct account for a larger share of citations, and rules on sources and titles for a smaller one. Editors with different rights also differ more in the kinds of rules they cite on these pages than they do across the edition as a whole. We found no clear shift in the mix of rules cited between the electoral period and the rest of the study. The association between editor roles and the rules cited was similar in the electoral period and over the full three years.

These results extend to the use of rules what earlier work found for their writing. The editions share a core of written rules \cite{hwang2022rules}, and also a core of cited ones, but they rank these rules differently and cite them on different topics. Earlier work on English talk pages also found that naming a rule is a minority practice \cite{viegas2007talk}, and the classification of English revisions with language models found that most of the edits that enact ``Verifiability'' do not invoke it \cite{hwang2026wikipie}. Explicit invocation is therefore a small, visible part of the work that the rules regulate, and the part that other editors can read and contest. The concentration of citations on contested pages, beyond their activity, agrees with the use of policies in talk page disputes described in earlier work \cite{kriplean2007community}, and the grouping of rules by where they are applied suggests that Wikipedia's own classification of the rules \cite{wp_listpolicies,wp_listguidelines} does not describe how they are combined in practice.

To the best of our knowledge, our method offers the widest language coverage to date for detecting explicit citations of Wikipedia policies and guidelines in edit summaries. It identifies rules cited with a project prefix, and familiarity with shortcuts may partly explain why experienced editors cite rules more often. We use the English network to group rules across editions, so these groups may miss associations specific to other language communities. Future work could extend the method to other language editions and adapt it to local ways of citing rules, including abbreviations that editors use without a prefix. A question this work leaves open is whether the rules named in edit summaries are the same that editors then discuss on talk pages, and whether naming a rule changes the outcome of the dispute that follows.

The DSA asks very large platforms to assess how their moderation affects electoral processes \cite{dsa2022}. On Wikipedia, much of this moderation is done by editors who invoke rules that their community wrote, and each invocation leaves a dated, public record. Measuring these records does not show whether moderation is effective, but it shows where, by whom and with which rules it is carried out. During the 2024 EP campaign, for example, editors cited rules at close to their usual rate, so a comparison of citation rates alone would have missed both the prominence of content and conduct rules on electoral pages and the stronger division of labour among their editors.

Applying the same method to every edition matters because Wikipedia's language communities share a core of rules, but even on pages about the same subject, editors in different communities draw on different parts of that core to explain their edits. Sharing written rules therefore does not mean sharing a practice of moderation. To understand how a platform governed by its own communities moderates content, it is not enough to read its rules: one has to observe which of them editors invoke, where and by whom. For the assessment of risks such as electoral disinformation, this suggests that Wikipedia is better assessed edition by edition than as a single platform, and that what changes around an election may lie in which rules are invoked and by whom rather than in how often.

\section*{Declarations}

\subsection*{Availability of data and materials}
The EP 2024 corpus and the code that builds it are available in the Zenodo repository \cite{abella2026zenodo}. The whole-edition analyses use the public Wikimedia history dumps \cite{wmf_mwhistory}. The policy citations detected in the six editions from 2023 to 2025 will be deposited in Zenodo (in preparation).

\subsection*{Competing interests}
The authors declare that they have no competing interests.

\subsection*{Acknowledgements}
We acknowledge funding from the DEM-Debate project, funded by the European Media and Information Fund (EMIF), which is managed by the Calouste Gulbenkian Foundation. We also acknowledge the support of the Agència de Gestió d'Ajuts Universitaris i de Recerca (AGAUR), Generalitat de Catalunya, through the research group CODES (2025 SGR 00032).

\subsection*{Authors' contributions}
D.A. and D.L. designed the study; D.A. collected the data and performed the analyses; D.A. and D.L. interpreted the results and wrote the manuscript. All authors read and approved the final manuscript.

\subsection*{Use of large language models}
The authors used the AI tools Claude (Anthropic), ChatGPT (OpenAI) and Copilot (Microsoft) to assist with programming and with editing the text. The authors checked all code, results and text, and take full responsibility for the content of the article.

\FloatBarrier
\bibliography{references}

\clearpage
\appendix
\section{Supplementary material}
\setcounter{figure}{0}
\renewcommand{\thefigure}{S\arabic{figure}}
\setcounter{table}{0}
\renewcommand{\thetable}{S\arabic{table}}

Each edition covers the items of its own country best, and about a fifth of those of other countries (median 0.22). Party and group pages are covered widely (median share 0.61 outside English), biographies much less (0.10), and women and men MEPs to the same extent (median difference under one percentage point). The small editions thus contribute mostly pages on their own politicians and on parties.

\begin{figure}[tp]
\centering
\includegraphics[width=\linewidth]{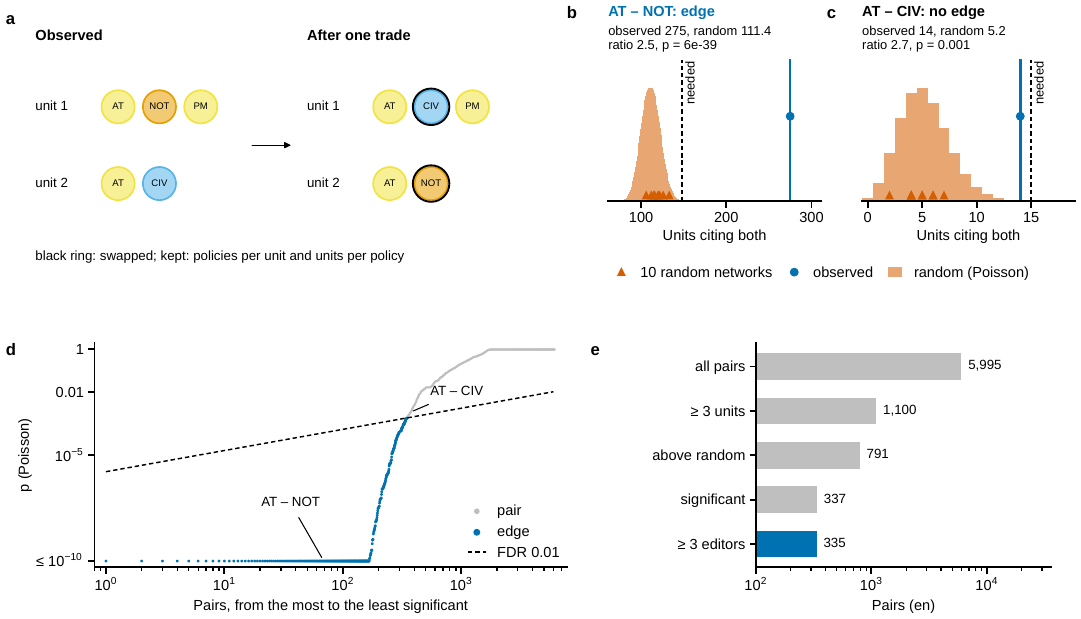}
\caption{\textbf{How a pair of policies becomes an edge}, with real pairs of the English network (24-hour units). (a) Curveball randomisation: two units are drawn at random; the policies they share (here AT) stay, and the others (NOT, CIV; black rings) are exchanged between them. Each unit keeps the number of policies it cites, and each policy the number of units in which it is cited. Many such swaps give one random incidence; the expected count of a pair is its mean over 60 random incidences. (b) Article titles--What Wikipedia is not (AT--NOT): Poisson distribution around the expected count (orange), counts in ten random incidences (triangles), the smallest count that passes the threshold (dashed) and the observed count (blue). (c) The same for Article titles--Civility (AT--CIV). (d) All pairs of the edition ordered by $p$-value, with the Benjamini--Hochberg line (0.01 $\times$ rank / number of pairs); blue pairs become edges. Values below $10^{-10}$ are drawn at the lower edge. (e) Pairs left after each filter.}
\label{fig:s1}
\end{figure}

The test separates pairs that are cited together more than expected from pairs that only look frequent. The two pairs in Fig.~\ref{fig:s1}b,c have similar ratios of observed to expected counts (2.5 and 2.7), but very different evidence. AT--NOT appears in 275 units against 111 expected, far above the threshold of 148. AT--CIV appears in 14 units against 5.2 expected. Its $p$-value of 0.001 exceeds the threshold of 0.00056 after correction for the 5,995 pairs tested. Of these 5,995 pairs, 1,100 are cited together in at least three units, 791 of them more often than expected, 337 pass the test and 335 also involve at least three editors (Fig.~\ref{fig:s1}e). The counts of the random incidences vary less than a Poisson variable (variance/mean 0.37--0.86), so the test is conservative: it may miss some real edges, but it is unlikely to add spurious ones.

\begin{figure}[bp]
\centering
\includegraphics[width=\linewidth]{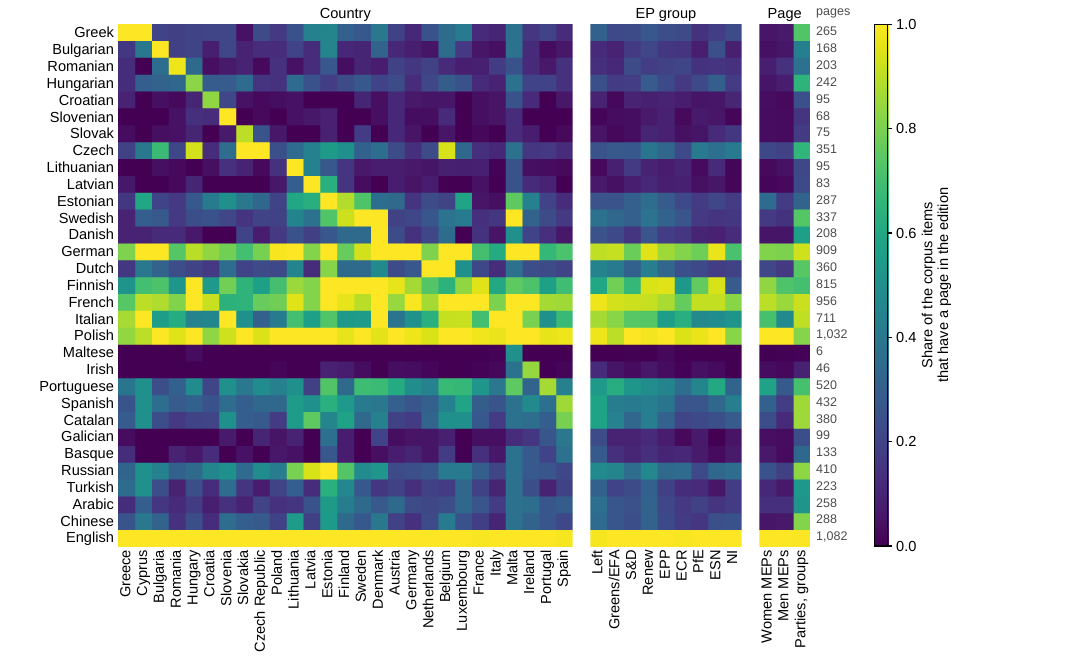}
\caption{\textbf{Which pages of the EP 2024 corpus each edition has.} Share of the corpus items about each country (left), each EP group (centre), and each kind of page (right) that have a page in the edition. An item is a Wikidata entity: an MEP, a national party or an EP group; the denominator counts the items with a page in any of the 31 editions. Editions are ordered by the country they cover most above the average edition; editions of languages not spoken in an EU country and English are at the bottom. The comparison by gender includes 486 MEPs recorded as men and 309 recorded as women. One MEP recorded as non-binary is outside this comparison. The rightmost column gives the number of corpus pages in each edition. Identity and Democracy, dissolved in 2024, is not shown.}
\label{fig:coverage}
\end{figure}

\begin{figure}[tp]
\centering
\includegraphics[width=\linewidth]{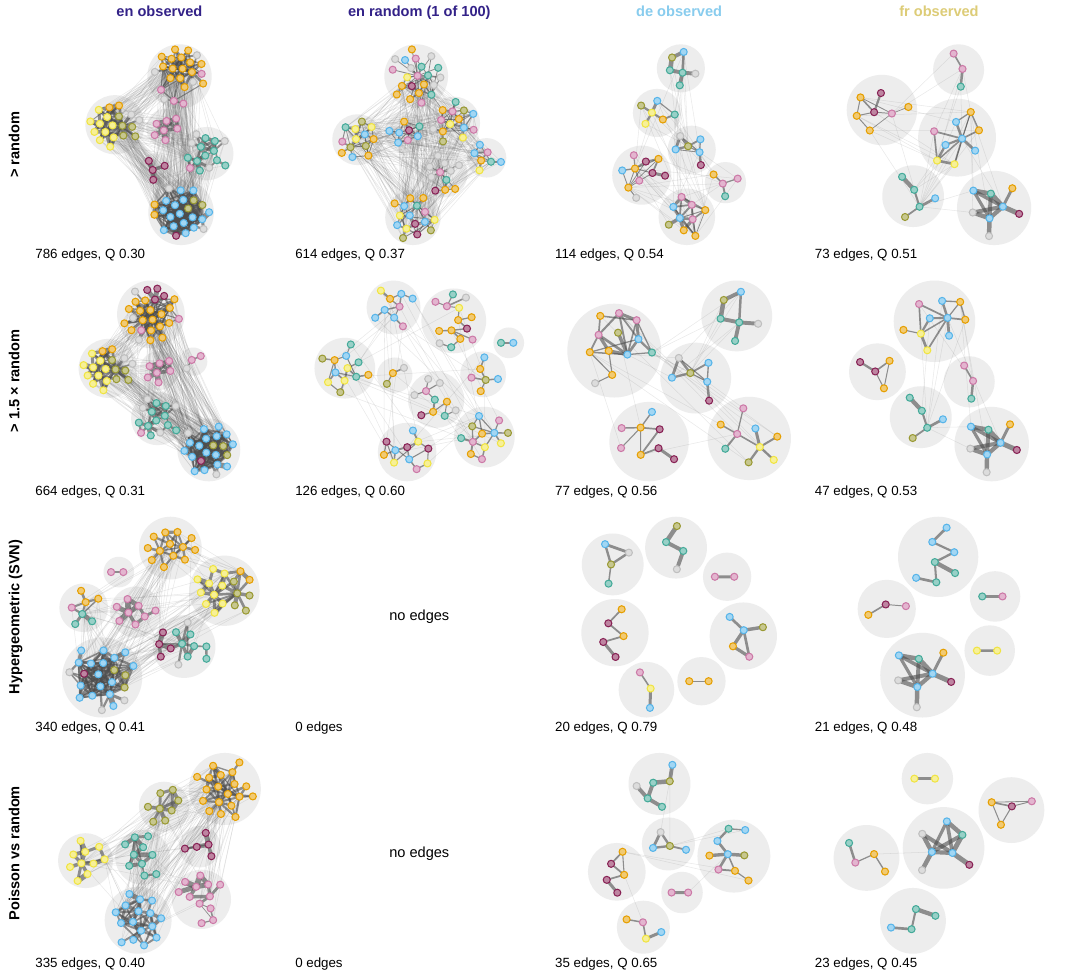}
\caption{\textbf{The network under four edge rules.} Rows: pairs observed more often than at random ($k/\mu>1$); pairs observed more than 1.5 times the random count; hypergeometric test of the statistically validated network (SVN) \cite{tumminello2011svn}; and the Poisson test against the curveball expectation, used in the paper. All rules require at least three units and three editors; both tests use a false discovery rate of 1\,\%. Columns: the observed English network, one of 100 random English networks built with the same rule, and the German and French networks. Grey discs are Louvain communities of each network; nodes are coloured by their community in the English Poisson network (light grey: absent from it; Table~\ref{tab:communities}). Edges and modularity $Q$ are given under each network.}
\label{fig:s2}
\end{figure}

The choice of edge rule matters because a network built from noise can also show communities. With the two rules that do not test the excess, the random networks have many edges and are even more modular than the observed ones ($Q=0.37$ against 0.30 for $k/\mu>1$, and 0.60 against 0.31 for the 1.5 threshold). Their communities therefore cannot be told apart from chance. With either test, the random networks have no edges. The two tests give almost the same English network (340 and 335 edges; adjusted Rand index of the communities 0.60), and the colours show that the large communities persist under every rule. We prefer the Poisson test because its expectation keeps the number of policies cited in each unit, whereas the hypergeometric model treats all units as exchangeable.

\begin{figure}[tp]
\centering
\includegraphics[width=\linewidth]{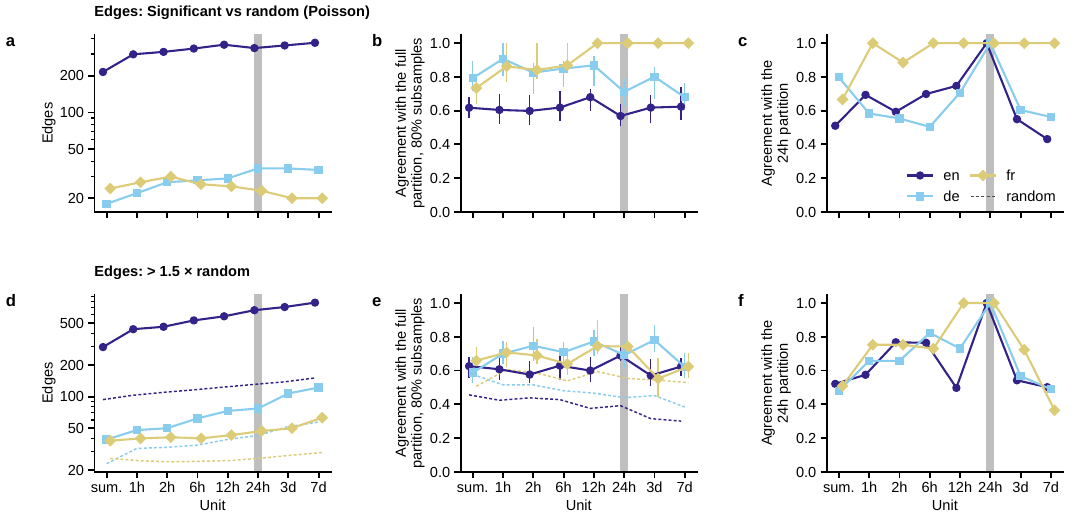}
\caption{\textbf{Sensitivity of the network to the unit and to the edge rule}, English, German and French. Units range from a single summary to runs with gaps of up to seven days. Top row: Poisson test (used in the paper). Bottom row: pairs observed more than 1.5 times the random count, without a test. (a, d) Edges per unit (log axis); the dotted line gives the edges of random networks built with the same rule (none for the Poisson test). The grey band marks the 24-hour unit. (b, e) Stability: adjusted Rand index with 80\,\% subsamples of the units (median and interquartile range, 100 subsamples). (c, f) Adjusted Rand index between the partition of each unit and the 24-hour partition.}
\label{fig:s5}
\end{figure}

The 24-hour unit is a choice, so we ask how much the network depends on it. With the Poisson test, the English network has 298--370 edges for every unit from one hour upwards, and its stability changes little (0.57--0.68). Partitions with 6- and 12-hour units are close to the 24-hour one (adjusted Rand index 0.70 and 0.75), whereas single summaries and seven-day runs give more different partitions (0.51 and 0.43). The 24-hour unit thus lies inside a range where the network is stable, not at an optimum. It also matches the daily scale of the three-revert rule. The rule without a test produces about twice as many edges, many of them also present in random networks, but a similar pattern across units.

\begin{figure}[tp]
\centering
\includegraphics[width=\linewidth]{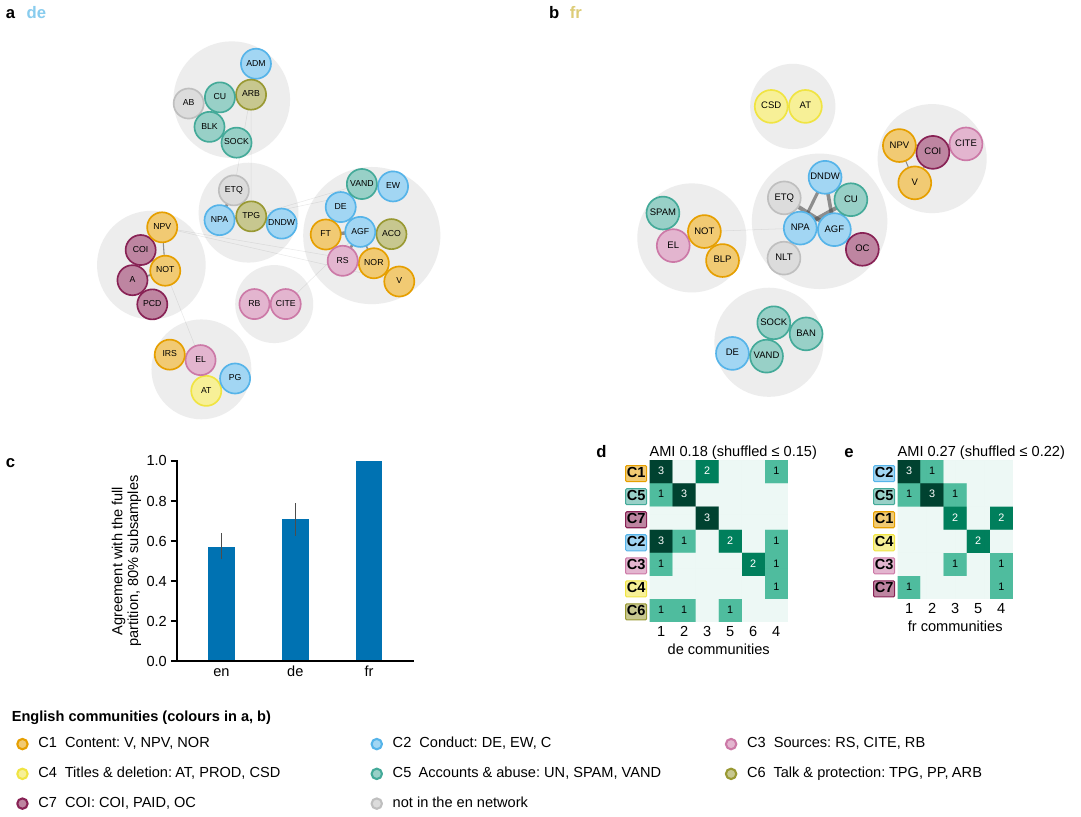}
\caption{\textbf{Networks of the German and French editions and their match with English.} Same construction as Fig.~\ref{fig:network}. (a) German network (30 policies, 35 edges). Grey discs are its own Louvain communities; nodes take the colour of the policy's English community (light grey: not in the English network). (b) The same for French (21 policies, 23 edges). (c) Stability: adjusted Rand index between the full partition and those of 100 subsamples of 80\,\% of the units, for English, German and French (median and interquartile range). (d) Policies shared by each English community (rows) and each German community (columns); the title gives the adjusted mutual information (AMI) and the 97.5th percentile of 1,000 shufflings. (e) The same for French. Bottom: English communities and their three most cited policies.}
\label{fig:s4}
\end{figure}

The German and French networks are small, and their structure should be read with caution. Their match with the English communities is only slightly above chance: adjusted mutual information 0.18 for German and 0.27 for French, compared with 97.5th percentiles of 0.15 and 0.22, respectively, for shuffled labels (Fig.~\ref{fig:s4}d,e). A few groups recur, such as sockpuppetry with blocking and checkuser in German, and with banning and vandalism in French, but most policies are grouped differently in each edition. The high stability of these partitions (0.71 and 1.0, against 0.57 in English; Fig.~\ref{fig:s4}c) reflects the small size of the networks rather than a stronger structure.

\begin{table}[H]
\caption{\textbf{Policies in each community of the English policy network.} Louvain communities of the English co-citation network (24\,h units, Poisson rule). Each community is named after the subject of its policies and identified by its most cited one, listed first. $n$: policies in the community. Units: 24\,h co-citation units of the network (out of 167{,}714) that cite at least one of its policies; a unit can count in several communities. Policies are ordered by the number of units that cite them (in parentheses); the prefix \emph{Wikipedia:} is omitted. Last row: policies of our list cited in English that have no edge in the network.}
\label{tab:communities}
\centering\scriptsize
\begin{tabularx}{\linewidth}{@{}>{\raggedright\arraybackslash}p{0.12\linewidth}rr>{\raggedright\arraybackslash}X@{}}
\toprule
Community & $n$ & Units & Policies (units citing each) \\
\midrule
\textbf{Content} & 19 & 48{,}027 & Verifiability (19{,}605), Neutral point of view (13{,}350), No original research (13{,}267), What Wikipedia is not (12{,}319), Biographies of living persons (9{,}373), Fringe theories (861), Be bold (844), Identifying reliable sources (medicine) (603), Record charts (125), Content forks (103), Do not create hoaxes (91), Plagiarism (48), Libel (44), Spoiler (36), Attack page (35), WikiProject Automobiles/Conventions (33), Offensive material (28), Accuracy dispute (23), Do not include the full text of lengthy primary sources (23) \\
\addlinespace
\textbf{Sources} & 12 & 89{,}821 & Reliable sources (78{,}244), Citing sources (64{,}373), Rollback (8{,}552), External links (5{,}897), Image use policy (502), Stand-alone lists (253), Non-free content (153), Copyrights (114), Political endorsements (103), Logos (32), Non-free content criteria (24), Non-free use rationale guideline (10) \\
\addlinespace
\textbf{Titles \& deletion} & 10 & 6{,}291 & Article titles (2{,}459), Proposed deletion (1{,}851), Speedy deletion (1{,}719), Deletion policy (1{,}339), Page mover (899), Copyright violations (110), Proposed deletion of biographies of living people (94), Wikipedia is not a dictionary (86), Please do not bite the newcomers (44), Revision deletion (30) \\
\addlinespace
\textbf{Talk \& protection} & 8 & 4{,}690 & Talk page guidelines (3{,}368), Protection policy (936), Arbitration/Policy (306), Arbitration Committee/CheckUser and Oversight (225), Ignore all rules (109), Signatures (42), Patent nonsense (35), Temporary account IP viewer (4) \\
\addlinespace
\textbf{Conduct} & 16 & 11{,}940 & Disruptive editing (6{,}841), Edit warring (4{,}090), Consensus (1{,}369), No personal attacks (967), Administrators (883), Editing policy (548), Policies and guidelines (372), Civility (292), Harassment (217), Canvassing (183), Dispute resolution (143), Do not disrupt Wikipedia to illustrate a point (141), Gaming the system (90), Assume good faith (46), Bot policy (28), Template editor (7) \\
\addlinespace
\textbf{COI} & 5 & 1{,}991 & Conflict of interest (1{,}545), Paid-contribution disclosure/sandbox (355), Ownership of content (272), Autobiography (27), Paid-contribution disclosure (18) \\
\addlinespace
\textbf{Accounts \& abuse} & 10 & 52{,}453 & Username policy (40{,}228), Spam (40{,}054), Vandalism (5{,}473), Blocking policy (4{,}879), Sockpuppetry (2{,}670), Banning policy (2{,}372), Days of the year (61), Stable version (17), CheckUser (16), Interface administrators (7) \\
\addlinespace
\textit{Not in the network} & 30 & -- & In the news/Recurring items (17), Oversight (17), Wikipedia is not for things made up one day (15), List of policies (13), Changing username/Guidelines (10), Courtesy vanishing (10), Clean start (9), Etiquette (8), No disclaimers (8), Arguments to avoid in edit wars (6), No legal threats (6), Global rights policy (5), Spam blacklist (5), Appealing a block (4), Deceased Wikipedians/Guidelines (4), Responding to threats of harm (4), Set index articles (4), Artist's impressions of astronomical objects (3), Child protection (3), Linking to external harassment (3), Arbitration Committee/Conflict of interest reports (2), Edit filter helper (2), Non-US copyrights (2), Open proxies (2), Public domain (2), Edit filter manager (1), IP block exemption (1), Reviewing pending changes (1), Scientific citation guidelines (1), Volunteer Response Team (1) \\
\bottomrule
\end{tabularx}
\end{table}

\begin{table}[H]
\caption{\textbf{Abbreviations of the policies} that appear in the network figures (Fig.~\ref{fig:network} and Supplementary Figs.~\ref{fig:s2} and \ref{fig:s4}), with the English title of each policy.}
\label{tab:abbrev}
\centering\footnotesize
\setlength{\tabcolsep}{3pt}
\begin{tabular}{@{}l>{\raggedright\arraybackslash}p{0.24\linewidth}l>{\raggedright\arraybackslash}p{0.24\linewidth}l>{\raggedright\arraybackslash}p{0.24\linewidth}@{}}
\toprule
\textbf{A} & Autobiography & \textbf{DNIF} & Do not include the full text of lengthy primary sources & \textbf{PAID} & Paid-contribution disclosure/sandbox \\
\textbf{AB} & Appealing a block & \textbf{DP} & Deletion policy & \textbf{PCD} & Paid-contribution disclosure \\
\textbf{ACO} & Arbitration Committee/CheckUser and Oversight & \textbf{DR} & Dispute resolution & \textbf{PDNB} & Please do not bite the newcomers \\
\textbf{AD} & Accuracy dispute & \textbf{DY} & Days of the year & \textbf{PE} & Political endorsements \\
\textbf{ADM} & Administrators & \textbf{EL} & External links & \textbf{PG} & Policies and guidelines \\
\textbf{AGF} & Assume good faith & \textbf{EP} & Editing policy & \textbf{PM} & Page mover \\
\textbf{AP} & Attack page & \textbf{ETQ} & Etiquette & \textbf{PN} & Patent nonsense \\
\textbf{ARB} & Arbitration/Policy & \textbf{EW} & Edit warring & \textbf{PP} & Protection policy \\
\textbf{AT} & Article titles & \textbf{FT} & Fringe theories & \textbf{PROD} & Proposed deletion \\
\textbf{BAN} & Banning policy & \textbf{GAME} & Gaming the system & \textbf{RB} & Rollback \\
\textbf{BB} & Be bold & \textbf{HAR} & Harassment & \textbf{RC} & Record charts \\
\textbf{BLK} & Blocking policy & \textbf{IA} & Interface administrators & \textbf{RD} & Revision deletion \\
\textbf{BLP} & Biographies of living persons & \textbf{IAR} & Ignore all rules & \textbf{RS} & Reliable sources \\
\textbf{BLPD} & Proposed deletion of biographies of living people & \textbf{IRS} & Identifying reliable sources (medicine) & \textbf{S} & Signatures \\
\textbf{BP} & Bot policy & \textbf{IUP} & Image use policy & \textbf{S2} & Spoiler \\
\textbf{C} & Consensus & \textbf{L} & Libel & \textbf{SAL} & Stand-alone lists \\
\textbf{C2} & Copyrights & \textbf{L2} & Logos & \textbf{SOCK} & Sockpuppetry \\
\textbf{CAN} & Canvassing & \textbf{NFC} & Non-free content & \textbf{SPAM} & Spam \\
\textbf{CF} & Content forks & \textbf{NFCC} & Non-free content criteria & \textbf{SV} & Stable version \\
\textbf{CITE} & Citing sources & \textbf{NFUR} & Non-free use rationale guideline & \textbf{TAIV} & Temporary account IP viewer \\
\textbf{CIV} & Civility & \textbf{NLT} & No legal threats & \textbf{TE} & Template editor \\
\textbf{COI} & Conflict of interest & \textbf{NOR} & No original research & \textbf{TPG} & Talk page guidelines \\
\textbf{CSD} & Speedy deletion & \textbf{NOT} & What Wikipedia is not & \textbf{UN} & Username policy \\
\textbf{CU} & CheckUser & \textbf{NPA} & No personal attacks & \textbf{V} & Verifiability \\
\textbf{CV} & Copyright violations & \textbf{NPV} & Neutral point of view & \textbf{VAND} & Vandalism \\
\textbf{DE} & Disruptive editing & \textbf{OC} & Ownership of content & \textbf{WAC} & WikiProject Automobiles/Conventions \\
\textbf{DNCH} & Do not create hoaxes & \textbf{OM} & Offensive material & \textbf{WIND} & Wikipedia is not a dictionary \\
\textbf{DNDW} & Do not disrupt Wikipedia to illustrate a point & \textbf{P} & Plagiarism &  &  \\
\bottomrule
\end{tabular}
\end{table}

\begin{table}[H]
\caption{\textbf{Electoral pages in the English policy network.} Top: share of the network produced by the English electoral pages. Bottom: the network rebuilt with the same rule (24\,h units, Poisson test, Benjamini--Hochberg at 0.01, same random reference and Louvain seeds) from all units (full), without the units on electoral pages, and without 20 random sets of other pages holding at least as many units (98--104; placebos: median and range). Kept, lost, new, Jaccard and adjusted Rand index are measured against the full network.}
\label{tab:ep_network}
\centering\footnotesize
\begin{tabular}{@{}lrrr@{}}
\toprule
\multicolumn{4}{@{}l}{\emph{Contribution of the electoral pages}} \\
\midrule
Units on electoral pages & \multicolumn{3}{l}{98 of 167{,}714 (0.058\,\%)} \\
Edges with at least one unit on electoral pages & \multicolumn{3}{l}{34 of 335} \\
Largest share of an edge's units on electoral pages & \multicolumn{3}{l}{1.7\,\% (1 of 60 units)} \\
\midrule
 & Full & Without electoral pages & Placebos \\
\midrule
Edges & 335 & 347 & 336 (330--345) \\
Edges kept & 335 & 330 & 326.5 (323--332) \\
Edges lost & 0 & 5 & 8.5 (3--12) \\
New edges & 0 & 17 & 9 (5--13) \\
Jaccard index of the edges & 1.000 & 0.938 & 0.952 (0.931--0.971) \\
Adjusted Rand index of the partition & 1.00 & 0.72 & 0.69 (0.46--0.89) \\
Modularity & 0.403 & 0.405 & 0.407 (0.403--0.414) \\
\bottomrule
\end{tabular}
\end{table}

\end{document}